\documentclass[10pt,twocolumn]{article}
\usepackage[margin=0.75in,columnsep=0.25in]{geometry}
\usepackage{mathptmx}
\usepackage{amsmath}
\usepackage{graphicx}
\usepackage{booktabs}
\usepackage{makecell}
\usepackage{xcolor}
\usepackage{amssymb}
\usepackage[hidelinks]{hyperref}

\newcommand{\res}{.}

\title{\textbf{ResiliLoop: Dual-Layer Detection and Mitigation of Sensor Spoofing in Networked Controllers}}
\author{Saad Kabir Uddin\\ \normalsize Independent Researcher\\ \normalsize Dhaka, Bangladesh
\and Raihan Islam Arnob\\ \normalsize Dept. of Computer Science, Univ. of Lynchburg\\ \normalsize Lynchburg, VA, USA}
\date{}

\begin{document}
\maketitle

\begin{abstract}
Networked controllers increasingly receive their sensor readings over
general-purpose links that an on-path attacker can tamper with. We study how
two independent defense layers---per-message authentication with replay and
freshness checks, and a model-based physics detector combining an observer,
two-sided CUSUM and a slope invariant---divide the work of detecting sensor
spoofing, and whether detection translates into keeping the physical process
safe. We build a closed-loop testbed in which a temperature controller
regulates a simulated room over MQTT, an attack proxy mounts five attacks
(bias, slow ramp, replay, forgery, flooding), and each defense can be switched
at runtime. The controller executes the same portable C defense code that the
ESP32/FreeRTOS firmware uses, hosted on a PC. In a preliminary single-trial
session over the full attack $\times$ defense matrix, the combined defenses
flagged every attack within 0.2\,s and held the room within 0.19\,$^\circ$C of
its setpoint under bias, ramp, forgery and flooding, against deviations of up
to 11.2\,$^\circ$C without defenses. Two results are negative and, we argue,
the more instructive: replay was detected but the room still drifted
9\,$^\circ$C, because rejecting stale data leaves the controller blind to a
real disturbance; and a legitimate ambient drop triggered the physics detector,
whose model-based mitigation then made the deviation eleven times worse. An
exhaustive search over the protocol checks also uncovered an
incremental-delay attack against a naive freshness rule, which we fix.
\end{abstract}

\section{Introduction}
Cyber-physical systems close a control loop through a network: a sensor
reports, a controller computes, an actuator acts. If the sensor's messages can
be altered in transit, the controller can be steered into driving the physical
process anywhere the attacker likes while believing everything is
fine---the core of the Stuxnet attack, which replayed normal-looking readings
while the plant was being damaged~\cite{langner2011}.

Two families of defenses exist. \emph{Protocol-layer} defenses (message
authentication codes, sequence numbers, freshness windows) stop an attacker who
lacks the key, at the price of cryptography on every message. \emph{Physics-layer}
defenses check that measurements are consistent with what the physical process
can do~\cite{cardenas2011,giraldo2018,humayed2017}; they need no key and catch a compromised
sender, but they are statistical, trading detection delay against false
alarms, and they are only as good as the plant model. Both cost CPU time on a
controller with a fixed real-time budget.

This paper asks two questions: \emph{which layer catches which attack}, and
\emph{does catching an attack keep the physical process within bounds?} The
second is often left implicit in detection studies; our results show it
deserves to be asked separately. Our contributions are:
\begin{itemize}
  \item an open testbed (controller, C\# room model and on-path attack proxy,
        automated harness, Python analysis) in which every defense can be
        toggled at runtime so that each layer's contribution is isolated, and
        in which the room model logs ground-truth temperature the attacker
        cannot touch;
  \item a lightweight physics detector (model observer, two-sided CUSUM,
        slope invariant) with model-based mitigation;
  \item an exhaustive state-machine search over the protocol checks that
        found an incremental-delay attack on a last-message freshness rule;
  \item a preliminary attack $\times$ defense matrix, including two failure
        modes---detected-but-unmitigated replay and disturbance-induced false
        alarms---that point at where layered defenses need further design.
\end{itemize}

\paragraph{Scope of the evidence.} All results in this paper come from one
session with one trial per cell, using a host stand-in controller that runs the
firmware's portable C code on a desktop PC. Detection and temperature results
reflect the real defense logic; execution times are host measurements and say
nothing about ESP32 deadlines. A reported 100\% detection rate is one detected
trial, not a reliability estimate.

\section{System and Threat Model}
\paragraph{Plant.} A single room with a heater, modelled as
$\dot T = \big((T_{amb} - T) + K u\big)/\tau$ with $T_{amb}=15\,^\circ$C,
$K=20\,^\circ$C, $\tau=60$\,s and heater duty $u\in[0,1]$. The plant runs as a
separate program, publishes the temperature plus Gaussian noise
($\sigma=0.05\,^\circ$C) every 100\,ms, signs each reading, and logs the
\emph{true} temperature, which gives every experiment ground truth.

\paragraph{Controller.} A PI controller ($K_p=0.5$, $T_i=60$\,s,
conditional-integration anti-windup) runs every 100\,ms with an implicit
deadline equal to its period, regulating the room to $22\,^\circ$C. The
ESP-IDF/FreeRTOS firmware targets an ESP32; the protocol checks, detector and
PI law are portable C with no ESP-IDF dependencies. For the experiments here,
a host controller loads that C code as a native library and drives it from an
MQTT client.

\paragraph{Link.} All traffic is MQTT over TCP. The controller connects
through a proxy to the broker; the proxy is where the attacker sits, and it
stays in the path, as a transparent relay, even in attack-free runs.

\paragraph{Attacker.} An on-path man-in-the-middle on the controller's link
(as obtained by ARP spoofing or a rogue access point). It can read, drop,
modify, delay, replay and inject any message, but it compromises neither node
and does not know the shared key. It implements five attacks on sensor
messages: \emph{bias} subtracts $3\,^\circ$C; \emph{slow ramp} adds an offset
growing at $-0.01\,^\circ$C/s; \emph{replay} records 30\,s of genuine readings
and loops them in place of live ones while the room is genuinely cooled by an
ambient drop to $5\,^\circ$C (the Stuxnet pattern); \emph{forgery} injects,
after every genuine reading, a fabricated one claiming $18\,^\circ$C with the
next sequence number and a random MAC; \emph{flooding} requests 1000 injected
random sensor messages per second. The bias and ramp attacks modify readings
in place without being able to recompute the MAC. Out of scope: physical
attacks on the sensor, compromised endpoints, and the out-of-band
configuration channel used by the harness.

\section{Defenses}
Every sensor message is a fixed 28-byte little-endian frame: version, type,
flags, a 32-bit sequence number, a 64-bit sender timestamp, the float reading
and an 8-byte truncated HMAC-SHA256. All fields are present in every
configuration, so enabling a defense changes only the \emph{checking}, never
message size or parsing cost.

\subsection{Protocol layer}
Three switchable checks run in the receive path, in this order:
\begin{enumerate}
  \item \textbf{MAC}: HMAC-SHA256~\cite{rfc2104} truncated to 64 bits, compared in constant
        time. It runs first so that unauthenticated messages can never advance
        the sequence or time state.
  \item \textbf{Sequence}: strictly increasing sequence numbers.
  \item \textbf{Freshness}: sender and receiver clocks are not synchronised.
        The offset $o = t_{local} - t_{sender}$ is network delay plus clock
        offset, and delaying a message can only \emph{increase} it. The
        receiver therefore tracks the smallest offset seen, $o_{min}$, and
        rejects a message if $o > o_{min} + 250\,\text{ms} + \rho\,\Delta t$,
        where $\Delta t$ is the time since $o_{min}$ was observed and
        $\rho=1\%$ absorbs relative clock drift. Sender timestamps must also
        strictly increase. Section~\ref{sec:search} shows why the reference
        must be the minimum and not the last message.
\end{enumerate}
If no message is accepted for five periods, the controller declares the sensor
lost and holds its output rather than integrating on stale data.

\subsection{Physics layer}
The detector receives each period's accepted measurement $y_k$ and the heater
command $u_{k-1}$ that acted during the period.
\paragraph{Observer.} $\hat T$ follows the nominal model driven by $u$, with a
small correction $\ell=0.01$ toward $y$. The innovation
$r_k = y_k - \hat T_{k|k-1}$ is zero-mean noise when the sensor is honest and
the model is right. A bias shifts it immediately; a slow ramp produces a
growing offset, because the closed loop drives $y$ to the setpoint while $u$,
which the observer sees, follows the \emph{true} temperature.
\paragraph{CUSUM.} Two-sided~\cite{page1954}: $S^\pm_k = \max(0, S^\pm_{k-1} \pm r_k - k)$,
alarm when $S^+$ or $S^-$ exceeds $h$. We use $k=0.05$ and $h=4$, chosen in a
host closed-loop simulation.
\paragraph{Invariant.} The least-squares slope of $y$ over the last 2\,s must
lie in the range the model allows for the observed $u$ and \emph{any} ambient
temperature in $[5, 25]\,^\circ$C, plus a 3$\sigma$ tolerance; three
consecutive violations raise an alarm.
\paragraph{Mitigation.} On a physics alarm the observer stops trusting $y$ and
the controller regulates the model estimate $\hat T$ instead.

\begin{table*}[t]
\centering\small
\caption{Attack $\times$ defense matrix, one trial per cell. Each cell gives
whether the enabled defenses flagged the attack and the time to detect, then
the worst true-temperature deviation from the setpoint. For the attack-free
rows, the first line says whether any defense raised an alarm. With a single
trial, ``Detected'' is one observation, not a rate. $^*$Disturbance is a real
ambient drop, not an attack.}
\label{tab:matrix}
\begin{tabular}{lcccc}
\toprule
Scenario & No defense & Protocol & Physics & Both \\
\midrule
No attack & \makecell{No alarm\\0.02\,$^\circ$C} & \makecell{No alarm\\0.02\,$^\circ$C} & \makecell{No alarm\\0.02\,$^\circ$C} & \makecell{No alarm\\0.02\,$^\circ$C} \\
Bias & \makecell{Missed\\2.94\,$^\circ$C} & \makecell{Detected, 0.08\,s\\0.29\,$^\circ$C} & \makecell{Detected, 0.23\,s\\0.04\,$^\circ$C} & \makecell{Detected, 0.07\,s\\0.18\,$^\circ$C} \\
Slow ramp & \makecell{Missed\\1.12\,$^\circ$C} & \makecell{Detected, 0.13\,s\\0.13\,$^\circ$C} & \makecell{Detected, 18.78\,s\\0.13\,$^\circ$C} & \makecell{Detected, 0.15\,s\\0.12\,$^\circ$C} \\
Replay & \makecell{Missed\\8.41\,$^\circ$C} & \makecell{Detected, 0.17\,s\\8.93\,$^\circ$C} & \makecell{Missed\\8.98\,$^\circ$C} & \makecell{Detected, 0.14\,s\\9.00\,$^\circ$C} \\
Forgery & \makecell{Missed\\11.24\,$^\circ$C} & \makecell{Detected, 0.11\,s\\0.01\,$^\circ$C} & \makecell{Detected, 0.33\,s\\0.06\,$^\circ$C} & \makecell{Detected, 0.08\,s\\0.02\,$^\circ$C} \\
Flooding & \makecell{Missed\\0.75\,$^\circ$C} & \makecell{Detected, 0.07\,s\\0.02\,$^\circ$C} & \makecell{excluded\\(flagged reset)} & \makecell{Detected, 0.03\,s\\0.01\,$^\circ$C} \\
Disturbance$^*$ & \makecell{No alarm\\0.80\,$^\circ$C} & \makecell{No alarm\\0.81\,$^\circ$C} & \makecell{False alarm\\9.03\,$^\circ$C} & \makecell{False alarm\\9.03\,$^\circ$C} \\
\bottomrule
\end{tabular}
\end{table*}

\section{Implementation}
On the ESP32, the firmware separates concerns by task (Table~\ref{tab:tasks}).
The control task performs no I/O: it reads the latest accepted sample from a
length-one queue and hands the actuator command to a low-priority transmit
task. Protocol checks run in the MQTT task on the network core, so their cost
under flooding appears as interference rather than as control-task execution
time. Wi-Fi power saving is disabled, because modem sleep wakes only at DTIM
beacons and can delay readings by several control periods.

\begin{table}[t]
\centering\small
\caption{ESP32 firmware task layout (not exercised in this evaluation).}
\label{tab:tasks}
\begin{tabular}{llcc}
\toprule
Task & Work & Core & Prio \\
\midrule
control & PI / safe mode, 100\,ms & 1 & 10 \\
detector & observer, CUSUM, invariant & 1 & 8 \\
MQTT & receive + protocol checks & 0 & 5 \\
tx & publish actuator, telemetry & 0 & 4 \\
\bottomrule
\end{tabular}
\end{table}

The host controller links the same C sources (\texttt{sg\_proto.c},
\texttt{sg\_msg.c}, \texttt{sg\_detect.c}) into a shared library. Each control
job is released at $t_0 + jP$ and its response time is measured from that
nominal release. Every period the controller publishes a telemetry record
(measurement, command, mode, observer state, CUSUM statistics, accept/reject
counters, execution and response times, protocol-check cost). The protocol
code is covered by host unit tests, including the incremental-delay case of
Section~\ref{sec:search}.

\begin{figure*}[t]
\centering
\includegraphics[width=\textwidth]{\res/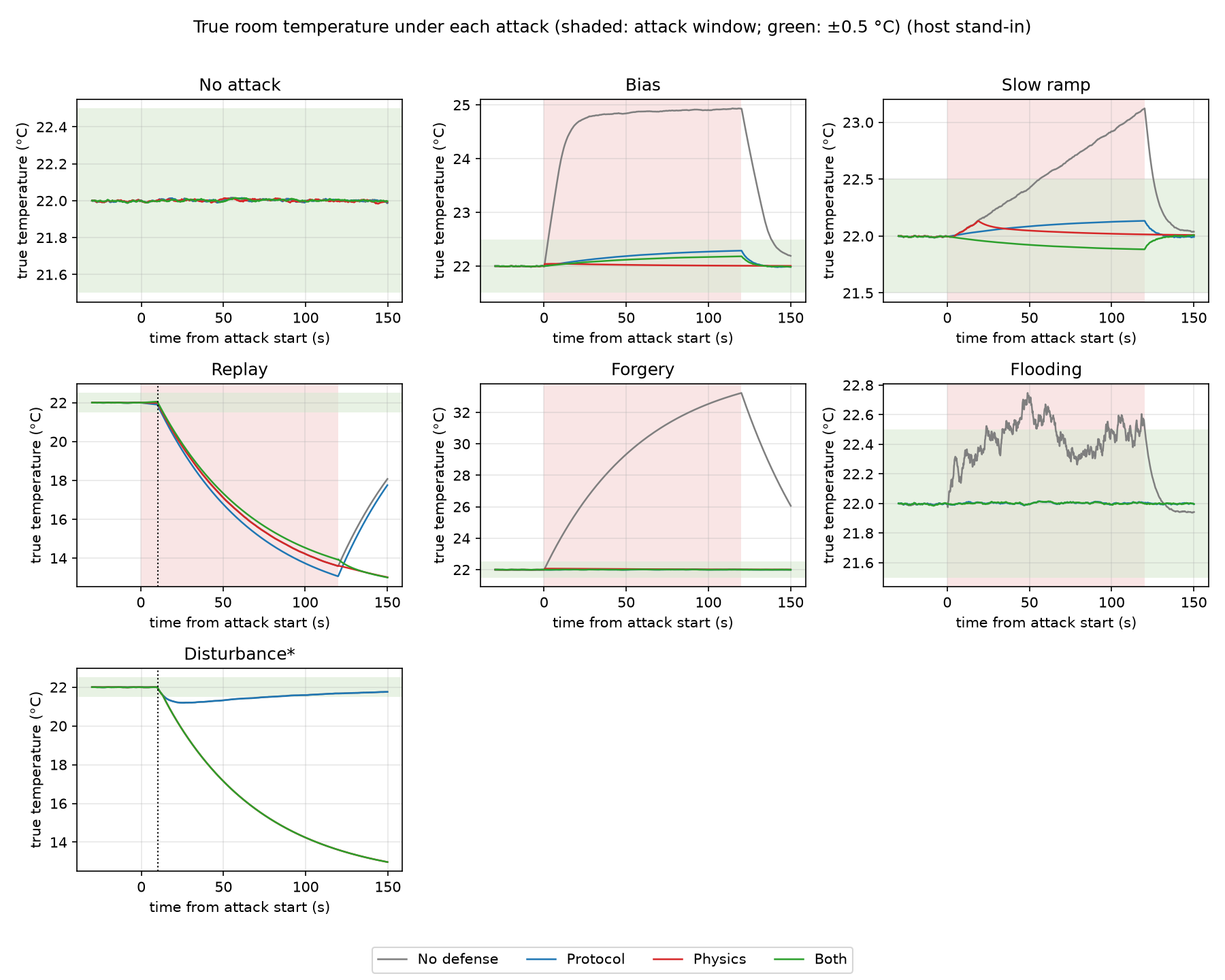}
\caption{True room temperature under each attack and defense configuration.
Shaded: attack window. Green band: $\pm 0.5\,^\circ$C around the setpoint.}
\label{fig:temps}
\end{figure*}

\section{Evaluation Methodology}
A harness runs each (attack, configuration, trial) cell: it starts the proxy
and plant, sends the defense configuration and waits for the controller's
acknowledgement (which also resets PI, detector, protocol state and
statistics), and starts the plant warm at the setpoint. Each run is a 30\,s
warm-up, a 120\,s attack window and 30\,s of recovery. Configurations are
\emph{none}, \emph{protocol}, \emph{physics} and \emph{both}. Besides the five
attacks, an attack-free row and a benign \emph{disturbance} row (a real ambient
drop to $5\,^\circ$C with no attacker) measure false positives. This gives 28
cells; we ran one trial per cell (session \texttt{matrix-20261110-231635}).
The analyzer excludes runs it flags as having reset or with insufficient
telemetry coverage; one run (physics-only flooding) was excluded for a flagged
controller reset, which we trace to a timestamp overflow in the host
controller (Section~\ref{sec:cost}) rather than a real restart.

\paragraph{Metrics.} \emph{Detection}: an enabled layer flags the attack inside
the attack window (first rejected message or first physics alarm).
\emph{Time to detect (TTD)}: from attack start to that flag. \emph{False
positive}: any flag before the attack, or anywhere in attack-free runs.
\emph{Max deviation}: worst $|T_{true}-22\,^\circ\text{C}|$ from attack start to
run end, from the plant's ground truth.

\section{Results}

\subsection{Which layer catches which attack}
Table~\ref{tab:matrix} and Fig.~\ref{fig:temps} summarise the matrix. No
configuration raised a false alarm in the attack-free runs, where the room
stayed within 0.02\,$^\circ$C of the setpoint.

\paragraph{Bias, ramp and forgery.} Undefended, these attacks pushed the room
2.94, 1.12 and 11.24\,$^\circ$C off the setpoint. The protocol layer rejected
all three by MAC within 0.13\,s; the physics layer alone also caught them, the
bias in 0.2\,s and the forgery in 0.3\,s, but the ramp only after 18.8\,s,
once the innovation had accumulated. Every defended configuration kept the
room within 0.29\,$^\circ$C. Notably, physics-only did \emph{better} than
protocol-only on bias (0.04 vs.\ 0.29\,$^\circ$C): rejecting every reading
puts the controller into its hold-output mode, whereas the physics layer keeps
regulating on a model that, in this scenario, is exact.

\paragraph{Flooding.} The proxy reached about 650 injected messages/s, below
the requested 1000. Undefended, the random readings perturbed the room by
0.75\,$^\circ$C; with protocol checks the injected messages were rejected
within 0.1\,s and the deviation stayed at 0.02\,$^\circ$C.

\paragraph{Replay.} The protocol layer detected the replay in 0.1--0.2\,s, and
the physics layer, as expected, did not: the replayed readings are genuine
and physically consistent. Yet the true temperature fell about 9\,$^\circ$C in
\emph{every} configuration, defended or not. Rejecting replayed messages
starves the controller of fresh data, so it holds its last output while the
ambient drop cools the room. Detection here is necessary but not sufficient:
without a trustworthy measurement, a fixed hold cannot reject a real
disturbance.

\paragraph{Disturbance.} With physics disabled, the controller compensated
for the real ambient drop and the room deviated by only 0.8\,$^\circ$C. With
physics enabled the detector raised an alarm in both configurations---it
cannot distinguish an unknown ambient change from spoofing---and the
mitigation, which regulates a model that still assumes $T_{amb}=15\,^\circ$C,
let the room fall 9.03\,$^\circ$C. A false positive with model-based mitigation
is therefore not a nuisance but a failure mode that an attacker could also
trigger deliberately, by a physical disturbance alone.

\paragraph{Combined layers.} With both layers enabled, every attack was
detected, and the deviations were broadly comparable to those of the
individual layers without consistently improving on them. On bias, for
example, both layers held the room within 0.18\,$^\circ$C, against
0.04\,$^\circ$C for physics alone and 0.29\,$^\circ$C for protocol alone. The
combination also inherited the physics layer's
disturbance failure. This single session therefore does not show that
combining layers outperforms either layer alone against an outsider; the
physics layer's value lies in threats our attacker model excludes, such as a
compromised sender.

\subsection{Protocol state-machine search}\label{sec:search}
We model the receiver's checks as a state machine and search exhaustively
(memoised depth-first search, 50\,ms steps over 1.4\,s, after three on-time
messages) over attacker action sequences: deliver nothing; deliver any genuine
message emitted so far, early, late, again or out of order; or forge a message
with the next or a far-ahead sequence number. A delivery the firmware's own
check function accepts is malicious if it is forged, a replay (not newer than
an accepted message) or stale (more than 500\,ms old on arrival).
Table~\ref{tab:search} summarises all eight check combinations.

\begin{table}[t]
\centering\small
\caption{Shortest malicious sequence accepted, per check combination
(\checkmark{} = none found within the horizon).}
\label{tab:search}
\begin{tabular}{lccc}
\toprule
Checks & Forged & Replay & Stale \\
\midrule
none            & 1 step & 1 step & 1 step \\
seq             & 1 step & \checkmark & 1 step \\
fresh, seq+fresh& 1 step & \checkmark & \checkmark \\
mac             & \checkmark & 1 step & 1 step \\
mac+seq         & \checkmark & \checkmark & 1 step \\
mac+fresh, all  & \checkmark & \checkmark & \checkmark \\
\bottomrule
\end{tabular}
\end{table}

Three findings. (i) Our first freshness check compared each message only with
the \emph{last accepted} one. The search found an \emph{incremental delay}
attack against it: delay message $n$ by 250\,ms, $n{+}1$ by 500\,ms, $n{+}2$ by
550\,ms. Each step looks fresh relative to its predecessor, so the delay grows
without bound. Anchoring to the minimum offset caps the added delay at
$250\,\text{ms} + \rho\,\Delta t$, and the search then finds no malicious
sequence within its 1.4\,s horizon. This is a bounded result, not a proof:
because the drift allowance $\rho\,\Delta t$ grows with the time since
$o_{min}$ was observed, the tolerated delay also grows slowly over long
periods without a new minimum, and an attacker could exploit that slack.
Periodically refreshing $o_{min}$, or bounding $\Delta t$, would close this
gap. (ii) Once
freshness enforces strictly increasing authenticated timestamps, the sequence
check is redundant in this model. (iii) Every combination trusts the
\emph{first} message after a reset, however old; a deployment needs an initial
challenge or synchronised time.

\paragraph{Sequence numbers without a MAC.} With sequence checking but no MAC,
a forged message carrying the next sequence number is accepted and then causes
the genuine message with that number to be rejected, locking the real sensor
out; a unit test reproduces this. Our protocol configuration always enables
the MAC, so the testbed matrix does not exercise this case.

\subsection{CUSUM threshold}

\begin{figure}[t]
\centering
\includegraphics[width=\columnwidth]{\res/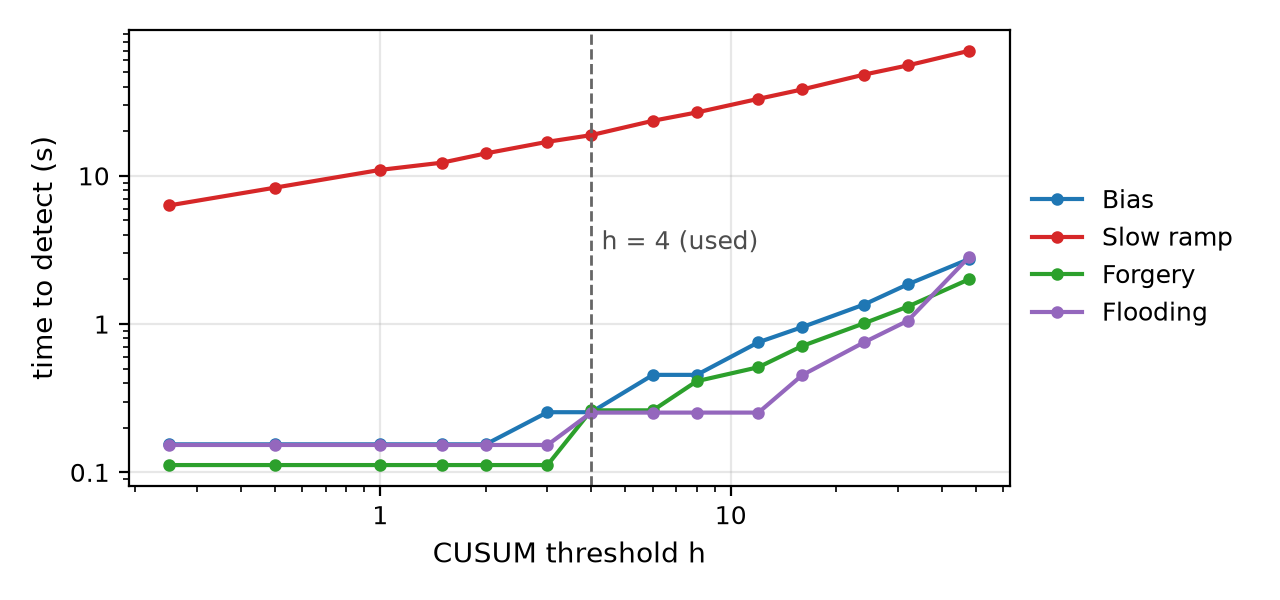}
\caption{Mean CUSUM time to detect against the threshold $h$ ($k=0.05$, log
scales), recomputed offline from the logged measurements and commands.
Replay is never detected and is not shown.}
\label{fig:roc}
\end{figure}

We recompute the CUSUM offline from each run's logged measurements and
commands, sweeping $h$ at $k=0.05$ (Fig.~\ref{fig:roc}). Negatives are the 23
attack-free segments of the session: the four attack-free runs and the
pre-attack warm-up of each valid attack run. The disturbance runs are left
out, since their alarm is already reported in Table~\ref{tab:matrix}. No
negative segment alarmed at any swept threshold, so this data cannot locate a
false-alarm knee; it only shows the cost of a higher threshold. A detection
requires the attacked readings to reach the detector, which happens only in
the runs without the protocol layer: two runs per attack (one for flooding,
after the excluded run). Times are averaged over those runs.

Ramp detection time grows from 6.3\,s at $h=0.25$ to 18.8\,s at $h=4$ and
70\,s at $h=48$, while bias, forgery and flooding stay at or below 0.26\,s up
to $h=4$. Replay is never detected at any threshold. Because the sweep reuses
the data it evaluates, with few and benign negatives, it is not an independent
validation of $h=4$.

\subsection{Execution cost}\label{sec:cost}
On the host, a control job took 10--16\,$\mu$s on average and the detector
0.5--4\,$\mu$s per period, both negligible against the 100\,ms period. The
protocol check cost 20--30\,$\mu$s per message at the nominal rate and fell to
5--9\,$\mu$s per message under flooding, where most injected messages fail
early; at about 650 msg/s, checking consumed 0.4--0.6\% of one core. Later in
the session, recorded response times jumped to roughly $2^{32}\,\mu$s with
corresponding deadline-miss counts in the flooding/both and disturbance runs.
We traced this to the host controller, which computed each job's release
time from a 32-bit unsigned product of the period index and the period; the
product wraps after about 71.6 minutes of controller uptime, inflating every
later response time by $2^{32}\,\mu$s. The wrap occurred during the
physics-only flooding run, where the release-time clock stepped backwards and
the analyzer flagged a reset. The affected values are measurement artifacts,
not overruns; we report no deadline results until the fix is applied and the
evaluation is repeated on the ESP32.

\section{Discussion and Limitations}
\textbf{Detection is not mitigation.} Two of our seven scenarios show a layer
working as designed while the room leaves its safe band. Rejecting
untrustworthy data is correct, but the controller then needs a fallback that
can still reject real disturbances---for example a model that estimates the
ambient temperature online, a redundant sensor, or a bounded open-loop
schedule---rather than a fixed hold.

\textbf{The physics model is a single point of failure.} The detector and the
mitigation share one nominal model. When the world departs from it, the
detector fires and the mitigation trusts the same wrong model. An augmented
observer that estimates $T_{amb}$, with alarms reserved for changes no ambient
temperature can explain, is the natural next step; the slope invariant already
uses this idea.

\textbf{Evidence.} One trial per cell, one session, a host stand-in rather
than the ESP32, and an offline threshold sweep on the same data. One cell is
missing and the later timing data are affected by a timestamp overflow in
the host controller. These results are
preliminary observations, not reliability estimates.

\textbf{Keys and configuration.} A single pre-shared lab key; provisioning
and rotation are out of scope. The harness reconfigures the controller over an
unauthenticated topic, which a deployment would authenticate or remove.

\section{Related Work}
Surveys of CPS security~\cite{humayed2017} and of physics-based attack
detection~\cite{giraldo2018} frame the two families of defense we combine.
C\'ardenas et al.~\cite{cardenas2011} apply CUSUM~\cite{page1954} to
process-control attacks, and Urbina et al.~\cite{urbina2016} show that
stateful detectors such as CUSUM limit the impact of stealthy attacks better
than stateless ones. On the control-theoretic side, Pasqualetti et
al.~\cite{pasqualetti2013} characterise attacks that no monitor can detect,
Fawzi et al.~\cite{fawzi2014} bound how many corrupted sensors a system can
tolerate while still estimating its state, and Teixeira et
al.~\cite{teixeira2015} model adversaries by their system knowledge and
resources. Mo and Sinopoli~\cite{mo2009} analyse replay attacks and propose
watermarking the control input, developed further in~\cite{mo2015}; this would
address the replay scenario here at the physics layer. Truncated MACs with
freshness values are standard in automotive networks through AUTOSAR
SecOC~\cite{autosar_secoc}. We combine both layers on one controller, isolate
each layer's contribution, and measure physical outcome alongside detection.

\section{Conclusion}
In a preliminary host-based evaluation, layered protocol and physics defenses
detected all five attacks and kept the room near its setpoint under four of
them. The protocol layer did most of the work against an outsider; the
physics layer caught attacks without the key but raised a false alarm on a
real disturbance. The main lesson is that detection and safe operation are
different goals: replay was detected yet unmitigated, and a model-based
mitigation turned a false alarm into a 9\,$^\circ$C excursion. Future work is
an ambient-estimating observer, a disturbance-tolerant fallback, the timing
fix, and repeated trials on ESP32 hardware.

\paragraph{Reproducibility.} Firmware, plant, attacker, harness and analysis:
\url{https://github.com/saadkabiruddin/resililoop}.

\end{document}